\documentclass[preprint,showpacs,superscriptaddress,groupedaddress,nofootinbib]{revtex4-2}
\usepackage{graphicx}
\usepackage{dcolumn}   
\usepackage{bm}   
\usepackage{amssymb}
\usepackage{color}

\usepackage{amsmath}
\usepackage{mathrsfs}
\usepackage{latexsym}
\usepackage{natbib}    
\usepackage[toc,page]{appendix}
\usepackage{braket}

\begin{document}

\title{A Dynamical Origin of Radial Acceleration Relations}

\author{Sandipan Sengupta}
\email{sandipan@phy.iitkgp.ac.in}
\affiliation{Department of Physics, Indian Institute of Technology Kharagpur, Kharagpur-721302, INDIA}

\begin{abstract}
We set up the Radial Acceleration Relations (RAR) for spiral  galaxies where the nonbaryonic effects are sourced by anisotropic stresses in the Einstein equations.
The analysis builds upon a set of newly found exact galactic solutions reflecting asymptotically flat rotation curves. Notably, this framework does not require the existence of any universal acceleration scale, in contrast with some of the modified gravity approaches (e.g. MOND). The RAR obtained for a small value of the averaged equation of state parameter is shown to be consistent with observations. The cases of the non-ideal dust and Einstein cluster spacetime are presented as candidate examples. Further, we find that any model attempting to solve the `dark matter' problem based on a traceless effective 4D energy-momentum tensor, such as Braneworld gravity, is incompatible with RAR.

\end{abstract}

\maketitle
\newpage


\section{Introduction}

The observations related to galactic rotation curves show that the test particles at sufficiently large distances from the galactic centre experience a gravitational potential that is much deeper than what could be expected from general relativity with standard model matter  \cite{rubin,*rubin1,roberts}. These suggest the potential existence of some invisible form of gravitating entity, in line with what was already known from the virial mass discrepancy in galaxy clusters \cite{zwicky}. The existence of `dark matter' \cite{bertone,salucci,einasto,nfw,servant} had been invoked to resolve this conundrum. However, there has been no experimental support  in its favour so far. Hence, it is important that diverse ideas beyond gravity theory with perfect fluid matter continue to be explored towards addressing this problem \cite{milgrom,*milgrom1,bek,mannheim,*mannheim1,harko,kar1,moffat,sobouti,
mendoza}. 

Apart from the non-Keplerian behaviour of rotation curves far away from the luminous mass, the empirical correlation between baryonic and non-baryonic effects in galaxies emerges as another intriguing aspect that begs for  a deeper theoretical understanding. Originally formulated as the `Mass Discrepancy Acceleration Relations' \cite{sanders1,mcgaugh2004}, these try to capture the relationship between the baryonic and non-baryonic accelerations of a test particle tracing the gravitational potential of a galaxy. For rotationally supported galaxies (spirals), a more refined correlation was discovered by McGaugh et al. \cite{mcgaugh}, christened as the Radial Acceleration Relations (RAR). These depict how the dynamical radial acceleration ($a$) sourced by the total baryonic and non-baryonic mass behaves as a function of the Newtonian radial acceleration ($a_N$) generated by baryons only. This work uses the Spitzer Photometry and Accurate Rotation Curves (SPARC) database for disc galaxies \cite{lelli2016}. According to these acceleration relations, the profile seems to approach the line $a=a_N$ at higher accelerations at distances closer to the luminous mass. Far away from the visible mass distribution where the acceleration drops by about three to four orders of magnitude, however, the relationship appears to be non-linear. Since the two sets of accelerations are inferred from mutually independent observations, the question as to whether General Relativity with some  energy-momentum tensor could lead to a precise correlation as the empirical RAR is a challenging one to answer. From our perspective, however, any theoretical formulation which could admit asymptotically flat rotation curves as dynamical solutions should also serve to clarify the origin of such a correlation. 
 
Here, our purpose is to show that when anisotropic stresses are present in the Einstein equations, the associated solutions could provide a dynamical explanation to the correlation between the dynamical and baryonic accelerations under certain restrictive conditions (on the spatially averaged equation of state). 
For concreteness, we work with a set of exact galactic metric solutions presented recently  \cite{sengupta26}. The associated rotation curves $v(r)$, apart from exhibiting asymptotically flat rotational velocity, show a mild decline for sufficiently high luminosity galaxies, as had been observed for the Milky Way and other cases \cite{eilers,*wang}. These solutions are parametrized by the spatially averaged equation of state parameter.  The origin of the energy momentum tensor could be either matter or geometry (e.g. extra dimension of zero length \cite{sengupta} or, in a special case, the Braneworld models \cite{rs,*rs1}). 
  
It should be emphasized that within this setting, we obtain the theoretical RAR without invoking a fundamental acceleration scale. This is in contrast with some of the modified gravity approaches, e.g. MOND \cite{milgrom,*milgrom1}.

We note that the potential role of anisotropic pressure in the context of galactic rotation curves had been considered occasionally in the earlier literature \cite{nucamendi,barranco,bharadwaj,lake}. These studies do not go beyond approximate solutions obtained under a set of special assumptions, though. Notably, the implications of pressure anisotropy in the context of radial acceleration relations had also not been explored earlier.

In the next section, we set up the radial acceleration equations resulting from the exact solutions exhibiting asymptotically flat rotation curves. In section-III, we obtain the RAR for the special cases of non-ideal `dust' and `radiation'. In section-IV, we find a solution for the Einstein cluster spacetime and find the associated RAR. We conclude our analysis with a few worthwhile remarks. 

\section{Radial acceleration relations}

We provide a brief review of the galactic metric solutions obtained in Ref.\cite{sengupta26} to begin with. The galactic potential  sufficiently far away from the luminous mass could be represented by spherically symmetric geometries of the form:
 \begin{eqnarray}\label{sph-sym}
ds^2=-f(r)dt^2+g(r) dr^2+r^2(d\theta^2+\sin^2 \theta d\phi^2),
\end{eqnarray}
We demand this to satisfy the Einstein field equations:
\begin{eqnarray}\label{EE}
R_{\alpha\beta}-\frac{1}{2}g_{\alpha\beta} R=T_{\alpha\beta}
\end{eqnarray}
In the above, we ignore the cosmological constant.
The right hand side could originate from either matter or pure geometry.
The field equations could then be rewritten in terms of the radially dependent variables $f(r),~g(r),~\rho(r),~P_r (r)$ and $P_\theta (r)=P_\phi(r)$. 

In this section we focus on solutions whose spatially averaged equation of state is a constant:
\begin{eqnarray}
\frac{\bar{P}}{\rho}~=~\frac{\frac{1}{3}[P_r (r)+P_\theta (r)+P_\phi(r)]}{\rho}~\equiv ~w~=~const.
\end{eqnarray}
For rotationally supported galactic spacetimes, the metric functions are typically characterized by the following large distance limit:
\begin{eqnarray}\label{fg-cond}
f(r)g(r)=\Big(\frac{r}{R}\Big)^{2\alpha}
\end{eqnarray} 
Assuming that the solutions to field equations (\ref{EE}) satisfies the above limit exactly, one obtains \cite{sengupta26}:
\begin{eqnarray}\label{fg}
f(r)~&=&~\beta\left(\frac{r}{R}\right)^{2\alpha}~-~ C_1 \left(\frac{r}{R}\right)^{\gamma_+}~+~C_2 \left(\frac{r}{R}\right)^{\gamma_-}\nonumber\\
~&=&~\Big(\frac{r}{R}\Big)^{2\alpha}g^{-1}(r)
\end{eqnarray}
where we define: \begin{eqnarray}
\beta&=&\frac{(1+3w)}{(1-2\alpha)(1+3w)+2\alpha(2+\alpha+3w)},\nonumber\\
\gamma_{\pm}&=&\frac{1}{2}
\left[-2-3w+\alpha\pm \Big((2+3w-\alpha)^2-4(1+3w)(1-2\alpha)\Big)^{\frac{1}{2}}\right],
\end{eqnarray} 
$C_{1,2}$ being the integration constants.

The metric solutions (\ref{fg}) correspond to anisotropic  pressure: $P_r\neq P_\theta$.
The circular velocity  of a massive test particle moving at the equatorial plane $\theta=\frac{\pi}{2}$ is given by: 
Thus, we obtain:
\begin{eqnarray}\label{vc}
v^2(r)&=&\frac{c^2rf'(r)}{2f(r)}\nonumber\\
&=&\frac{\Big[\alpha\beta- \frac{1}{2}  C_1 \gamma_+\left(\frac{r}{R}\right)^{\gamma_+ -2\alpha}+\frac{1}{2} C_2 \gamma_-\left(\frac{r}{R}\right)^{\gamma_- - 2\alpha}\Big]c^2}{\beta -C_1 \left(\frac{r}{R}\right)^{\gamma_+ - 2\alpha}+C_2 \left(\frac{r}{R}\right)^{\gamma_-- 2\alpha}}
\end{eqnarray}
 Using the expressions for $\gamma_\pm$, the above clearly corresponds to a flat rotation curve ($\frac{v^2(r)}{c^2}\rightarrow \alpha$) as $r\rightarrow \infty$ provided we have: $w>-\frac{1}{3}$.
Here we assume: $w\geq 0$. $\alpha$ is manifestly a small parameter, being typically of the order of  $10^{-5}-10^{-8}$ for spirals. 

The total or dynamical radial acceleration is given by:
\begin{eqnarray*}\label{a}
a(r)\equiv\frac{v^2(r)}{r}
\end{eqnarray*}
This may be contrasted with the Newtonian acceleration sourced by the baryonic mass $M_B$, defined as:
\begin{eqnarray*}\label{a-n}
a_N(r)\equiv\frac{GM_B}{r^2}
\end{eqnarray*}
Using eq.(\ref{vc}), the general expression for the total radial acceleration reads: 
\begin{eqnarray}\label{small-a1}
a(r)=\frac{\alpha\beta- \frac{1}{2}  C_1 \gamma_+\left(\frac{r}{R}\right)^{\gamma_+ -1 -2\alpha}+\frac{1}{2} C_2 \gamma_-\left(\frac{r}{R}\right)^{\gamma_- -1 - 2\alpha}}{\beta -C_1 \left(\frac{r}{R}\right)^{\gamma_+ - 2\alpha}+C_2 \left(\frac{r}{R}\right)^{\gamma_-- 2\alpha}}
\end{eqnarray}

In what follows next, we obtain the RAR resulting from the dynamical solutions discussed above. We consider the two cases of a small and a large (spatially averaged) equation of state parameter separately.

\subsection{Small EOS:}

Let us consider the radial acceleration relations where the averaged equation of state parameter satisfies: $(0\lesssim w<<1)$.
In this case, the dynamical acceleration (\ref{small-a1}) is defined by: $\gamma_\pm\approx-1\pm \sqrt{\alpha}+\frac{\alpha-3w}{2}$ and $\beta\approx \frac{1+3w}{1+2\alpha+3w}$, where we ignore the quadratic and higher order terms in the small parameters $\alpha$ and $w$, these being practically irrelevant.
From the Newtonian limit of the metric, we obtain:
\begin{eqnarray}\label{c-}
C_1-C_2~=~\frac{2GM_B}{Rc^2},
\end{eqnarray}
$M_B$ here denoting the baryon mass at the interior.
We assume that the galactic metric could be joined  to an asymptotically flat metric. We choose this exterior metric to be Schwarzschild, to be glued to the halo metric at the interior across the halo boundary $r=R$. Demanding that the metric be continuous and  differentiable ($C^1$) at $r=R$, we find:
\begin{eqnarray}\label{c+}
C_1+C_2~\approx~ 3w\Big[\frac{GM_B}{\sqrt{\alpha}Rc^2}+\frac{2\sqrt{\alpha}(3w-\alpha)}{3w(1+3w+2\alpha)}\Big]
\end{eqnarray}
Under the weak-field  approximation $|C_{1,2}|<<1$, which is a reasonable assumption for galactic spacetimes, 
the acceleration then becomes:
\begin{eqnarray}\label{small-a2}
a&~\approx~ &\frac{\alpha c^2}{r}+\frac{C_1 R c^2}{2\beta r^2}\Big(1-\sqrt{\alpha}+\frac{3}{2}(\alpha+w)\Big) \Big[1+(\sqrt{\alpha}-\frac{3}{2}(\alpha+w))\ln\Big(\frac{r}{R}\Big)+\frac{\alpha-3w\sqrt{\alpha}}{2}\Big(\ln\Big(\frac{r}{R}\Big)\Big)^2\Big]\nonumber\\
&~-~&\frac{C_2 R c^2}{2\beta r^2}\Big(1+\sqrt{\alpha}+\frac{3}{2}(\alpha+w)\Big) \Big[1-(\sqrt{\alpha}+\frac{3}{2}(\alpha+w))\ln\Big(\frac{r}{R}\Big)+\frac{\alpha+3w\sqrt{\alpha}}{2}\Big(\ln\Big(\frac{r}{R}\Big)\Big)^2\Big]
\end{eqnarray}
This contains two further special cases, elucidated below.

\subsection*{Case (i): $1>>w>>\alpha$}
Let $w$ be greater than $\alpha$ by a few orders of magnitude (e.g. $w\sim \sqrt{\alpha}$). The total acceleration (\ref{small-a2}) then reduces to:
\begin{eqnarray}\label{small-a3}
a&~\approx~ &\frac{\alpha c^2}{r}+\frac{(C_1-C_2) R c^2}{2\beta r^2}\Big[1+\frac{3w}{2}\Big(1-\ln\Big(\frac{r}{R}\Big)\Big)\Big]-\frac{(C_1+C_2) R c^2}{2\beta r^2}\sqrt{\alpha}\Big[1-\ln\Big(\frac{r}{R}\Big)\Big]
\end{eqnarray}
Using (\ref{c-}) and (\ref{c+}) in (\ref{small-a3}), we find:
\begin{eqnarray}\label{a-3}
a&~\approx ~&\frac{\alpha c^2}{r}+\frac{GM_B }{r^2} -\Big[\frac{3w\alpha c^2 R}{(1+3w)\beta r^2}\Big]\ln\Big(\frac{eR}{r}\Big)\nonumber\\
&~=~&\sqrt{a_0 a_N}+\frac{1}{\beta}a_N-\frac{3w \Big(\frac{a_0 R}{\alpha c^2}\Big)}{2(1+3w)\beta}a_N \ln\Big(\frac{e^2 R^2 a_N}{GM_B}\Big)
\end{eqnarray}
In the last line above, we have defined: $a_0\equiv \frac{\alpha^2 c^4}{GM_B}$. Note that we do not assume or demand this (emergent) acceleration scale to be universal. It manifestly depends on $\alpha$ and $M_B$, which in principle varies from galaxy to galaxy. 

\subsection*{Case (ii): $w\lesssim\alpha$}
 When $w$ satisfies $w<<\sqrt{\alpha}$, it could be smaller than or of the same order of magnitude as $\alpha$. In this case, the acceleration equation (\ref{small-a2}) reads:
 \begin{eqnarray}
 a~\approx~ \frac{\alpha c^2}{r}+\frac{(C_1-C_2) R c^2}{2\beta r^2}-\frac{(C_1+C_2) R c^2}{2\beta r^2}\sqrt{\alpha}\Big[1-\ln\Big(\frac{r}{R}\Big)\Big]
 \end{eqnarray}
 Proceeding as earlier, the above expression becomes:
 \begin{eqnarray}\label{a-4}
a~\approx~\sqrt{a_0 a_N}+\frac{1}{\beta}a_N-\frac{1}{4\beta}\Big[3w+\frac{2\alpha(3w-\alpha)Rc^2}{(1+3w+2\alpha)GM_B}\Big]a_N \ln\Big(\frac{e^2 R^2 a_N}{GM_B}\Big)
\end{eqnarray}

Note that the difference between the cases (i) and (ii) lies in the logarithmic correction.
In both cases though, we obtain the following extremal limits:
\begin{eqnarray}
a~&\rightarrow&~ a_N \mathrm{~~as~~} a_N>>a_0,\nonumber\\
a~&\rightarrow& ~\sqrt{a_0 a_N} \mathrm{~~as~~} a_N<<a_0
\end{eqnarray}
The above limits follow due to the fact that the logarithmic terms remain subleading for both small and large $a_N$. The high acceleration limit reflects the Newtonian correspondence. The latter shows that at outer galactic regions far away from luminous mass, a nonlinear relation takes over.


\subsection{Large EOS:}
Here, we consider the other possibility: $w\lesssim 1$. In this case, the metric is given by eq.(\ref{fg}), where: 
\begin{eqnarray*}
\beta~\approx~ \frac{1+3w}{1+3w+2\alpha},~\gamma_+~\approx~ -1+\Big(2+\frac{1}{3w}\Big)\alpha,~\gamma_{-}~\approx~ -1-3w-\Big(1+\frac{1}{3w}\Big)\alpha
\end{eqnarray*}
Next, using the Newtonian limit, we have:
\begin{eqnarray}\label{c-1}
C_1 ~=~\frac{2GM_B}{c^2 R}
\end{eqnarray}
The continuity and differentiability of the metric at the boundary $r=R$, where it is joined to the Schwarzschild metric, leads to:
\begin{eqnarray}\label{c-2}
C_2~\approx ~2\alpha\Big[\frac{1}{1+3w}-\Big(\frac{1+6w}{9w^2}\Big)\frac{M_B}{R}\Big]
\end{eqnarray}

As a result, the RAR for a large $w$ takes the following form:
\begin{eqnarray}\label{a-5}
a~&\approx &~\frac{\alpha c^2}{r}~-~\frac{C_1  c^2}{2\beta R}(\gamma_+-2\alpha)\Big(\frac{r}{R}\Big)^{-2+\frac{\alpha}{3w}}~+~\frac{C_2  c^2}{2\beta R}(\gamma_--2\alpha)\Big(\frac{r}{R}\Big)^{-2-3w-\Big(3+\frac{1}{3w}\Big)\alpha}\nonumber\\
~&\approx &~\frac{\alpha c^2}{r}~+~\frac{C_1 R c^2}{2\beta r^2}\Big[1+\frac{\alpha}{3w}\Big(\ln\Big(\frac{r}{R}\Big)-1\Big)\Big]\nonumber\\
~&-&~\frac{C_2  R^{1+3w}c^2}{2\beta r^{2+3w}}\Big[1+3w+\alpha\Big(3+\frac{1}{3w}-\Big(4+9w+\frac{1}{3w}\Big)\ln\Big(\frac{r}{R}\Big)\Big)\Big]
\end{eqnarray}
In writing the above, we have ignored the small $o(\alpha^2)$ corrections. 
Inserting (\ref{c-1}) and (\ref{c-2}) into eq.(\ref{a-5}), and omitting the subleading terms in the expansion, we then obtain:
\begin{eqnarray}\label{a-6}
a~=~\sqrt{a_0 a_N}+\frac{1}{\beta}a_N- \frac{\alpha}{\beta}\Big(\frac{c^2}{R}\Big)\Big(\frac{GM_B}{R^2}\Big)^{-1-\frac{3w}{2}}a_N^{1+\frac{3w}{2}}-\frac{\alpha }{6\beta w}a_N \ln\Big(\frac{e^2 R^2 a_N}{GM_B}\Big)
\end{eqnarray}
The emergent acceleration scale $a_0$ above is defined exactly as earlier. Note that while the high acceleration limit is similar to the case of small $w$, the low acceleration limit reflects a strong departure from the Newtonian behaviour: 
\begin{eqnarray}
a\sim a_N^{1+\frac{3w}{2}} \mathrm{~~as~~}a_N>>a_0
\end{eqnarray}

\section{Examples}

We now discuss the acceleration relations for specific examples representative of the small and large averaged EOS, respectively. 

\subsection{Non-ideal `dust':}

The case $w=0$ encodes an anisotropic generalization of the ideal dust. The associated  metric is given by \cite{sengupta26}:
\begin{eqnarray}\label{w0}
f(r)~=~\frac{1}{(1+2\alpha+2\alpha^2)}\Big(\frac{r}{R}\Big)^{2\alpha}-C_1 \Big(\frac{r}{R}\Big)^{\frac{1}{2}\Big[-2+\alpha+\sqrt{\alpha(4+\alpha)}\Big]}+C_2 \Big(\frac{r}{R}\Big)^{\frac{1}{2}\Big[-2+\alpha-\sqrt{\alpha(4+\alpha)}\Big]}
\end{eqnarray}
The density and pressure components read:
\begin{eqnarray}\label{pw0}
8\pi G\rho &~=~&\frac{1}{r^2}\Bigg[\frac{2\alpha(1+\alpha)}{1+2\alpha+2\alpha^2}-\frac{C_1}{2}(3\alpha-\sqrt{\alpha(4+\alpha)})\left(\frac{r}{R}\right)^{-1-\alpha+\frac{1}{2}\sqrt{\alpha(4+\alpha)}}\nonumber\\
&+& \frac{C_2}{2}(3\alpha+\sqrt{\alpha(4+\alpha)})\left(\frac{r}{R}\right)^{-1-\alpha-\frac{1}{2}\sqrt{\alpha(4+\alpha)}}\Bigg],\nonumber\\
8\pi G P_r &~=~&\frac{1}{r^2}\Bigg[-\frac{2\alpha^2}{1+2\alpha+2\alpha^2}-\frac{C_1}{2}(\alpha+\sqrt{\alpha(4+\alpha)})\left(\frac{r}{R}\right)^{-1-\alpha+\frac{1}{2}\sqrt{\alpha(4+\alpha)}}\nonumber\\
&+& \frac{C_2}{2}(\alpha-\sqrt{\alpha(4+\alpha)})\left(\frac{r}{R}\right)^{-1-\alpha-\frac{1}{2}\sqrt{\alpha(4+\alpha)}}\Bigg],\nonumber\\
8\pi G P_\theta &~=~&\frac{1}{r^2}\Bigg[\frac{\alpha^2}{(1+2\alpha+2\alpha^2)}+\frac{C_1}{4}(\alpha+\sqrt{\alpha(4+\alpha)})\left(\frac{r}{R}\right)^{-1-\alpha+\frac{1}{2}\sqrt{\alpha(4+\alpha)}}\nonumber\\
&-& \frac{C_2}{4}(\alpha-\sqrt{\alpha(4+\alpha)})\left(\frac{r}{R}\right)^{-1-\alpha-\frac{1}{2}\sqrt{\alpha(4+\alpha)}}\Bigg]~=~8\pi G P_\phi
\end{eqnarray}
 Note that in this asymptotic limit, $\frac{P_r}{\rho}\rightarrow -\alpha,~\frac{P_\theta}{\rho}\rightarrow \frac{\alpha}{2}$. Thus, all the components are of the order of $\alpha$. This geometry satisfies the energy conditions \cite{sengupta26}.

The RAR for $w=0$ is obtained as, using (\ref{a-4}):
\begin{eqnarray}\label{a-dust}
a~\approx~\sqrt{a_0 a_N}+(1+2\alpha)a_N+\Big[\frac{R}{2 c^2}\Big]a_0 a_N \ln\Big(\frac{e^2 R^2 a_N}{GM_B}\Big)
\end{eqnarray}


\subsection{Non-ideal `radiation':}

Next, as a prototype of a large EOS, let us consider the anisotropic generalization of radiation: $w=\frac{1}{3}$. The metric reads \cite{sengupta26}: 
\begin{eqnarray}\label{f-radn}
f(r)~=~\frac{1}{(1+\alpha+\alpha^2)}\Big(\frac{r}{R}\Big)^{2\alpha}-C_1 \left(\frac{r}{R}\right)^{\frac{1}{2}\Big[-3+\alpha+\sqrt{1+10\alpha+\alpha^2}\Big]}+C_2 \left(\frac{r}{R}\right)^{\frac{1}{2}\Big[-3+\alpha-\sqrt{1+10\alpha+\alpha^2}\Big]}
\end{eqnarray}
The solution for the components of the energy-momentum tensor is displayed below:
\begin{eqnarray}
8\pi G\rho &~=~&\frac{1}{r^2}\Bigg[\frac{\alpha(1+\alpha)}{(1+\alpha+\alpha^2)}+\frac{C_1}{2}(-1-3\alpha+\sqrt{1+10\alpha+\alpha^2})\left(\frac{r}{R}\right)^{\frac{1}{2}(-3-3\alpha+\sqrt{1+10\alpha+\alpha^2})}\nonumber\\
&+& \frac{C_2}{2}(1+3\alpha+\sqrt{1+10\alpha+\alpha^2})\left(\frac{r}{R}\right)^{\frac{1}{2}(-3-3\alpha-\sqrt{1+10\alpha+\alpha^2})}\Bigg]\nonumber\\
8\pi G P_r &~=~&\frac{1}{r^2}\Bigg[\frac{\alpha(1-\alpha)}{(1+\alpha+\alpha^2)}+\frac{C_1}{2}(1-\alpha-\sqrt{1+10\alpha+\alpha^2})\left(\frac{r}{R}\right)^{\frac{1}{2}(-3-3\alpha+\sqrt{1+10\alpha+\alpha^2})}\nonumber\\
&+& \frac{C_2}{2}(-1+\alpha-\sqrt{1+10\alpha+\alpha^2})\left(\frac{r}{R}\right)^{\frac{1}{2}(-3-3\alpha-\sqrt{1+10\alpha+\alpha^2})}\Bigg]\nonumber\\
8\pi G P_\theta &~=~&\frac{1}{r^2}\Bigg[\frac{\alpha^2}{(1+\alpha+\alpha^2)}+\frac{C_1}{2}(-1-3\alpha+\sqrt{1+10\alpha+\alpha^2})\left(\frac{r}{R}\right)^{\frac{1}{2}(-3-3\alpha+\sqrt{1+10\alpha+\alpha^2})}\nonumber\\
&+& \frac{C_2}{2}(1+3\alpha+\sqrt{1+10\alpha+\alpha^2})\left(\frac{r}{R}\right)^{\frac{1}{2}(-3-3\alpha-\sqrt{1+10\alpha+\alpha^2})}\Bigg]~=~8\pi G P_\phi
\end{eqnarray}
In contrast with the `dust', the radial EOS becomes very large (stiff) as $r\rightarrow \infty$.
Using eq.(\ref{a-6}), the RAR in this case is obtained as:
\begin{eqnarray}\label{a-rad}
a
~\approx~\sqrt{a_0 a_N}+a_N+\alpha\Big[a_N-\frac{a_N}{2} \ln\Big(\frac{e^2 R^2 a_N}{GM_B}\Big)-\Big(\frac{c^2}{Ra_0}\Big)\Big(\frac{GM_B}{R^2}\Big)^{-\frac{3}{2}}a_N^{\frac{3}{2}}\Big]
\end{eqnarray}
In the limit of low and high accelerations, $a\sim a_N^{\frac{1}{2}}$ and $a\sim a_N^{\frac{3}{2}} $, respectively. 

\begin{figure}
\includegraphics[scale=.67]{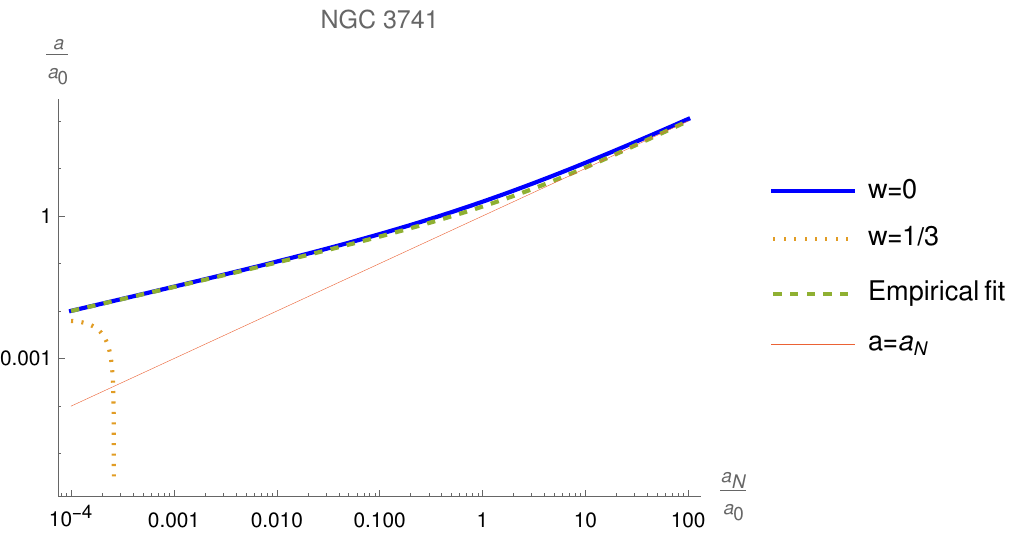}
\caption{RAR obtained for the dwarf spiral NGC 3741, the parameter values being $a_0=1.88\times 10^{-10}~ ms^{-2},~\alpha=2.78\times 10^{-8}$}
%
\includegraphics[scale=.67]{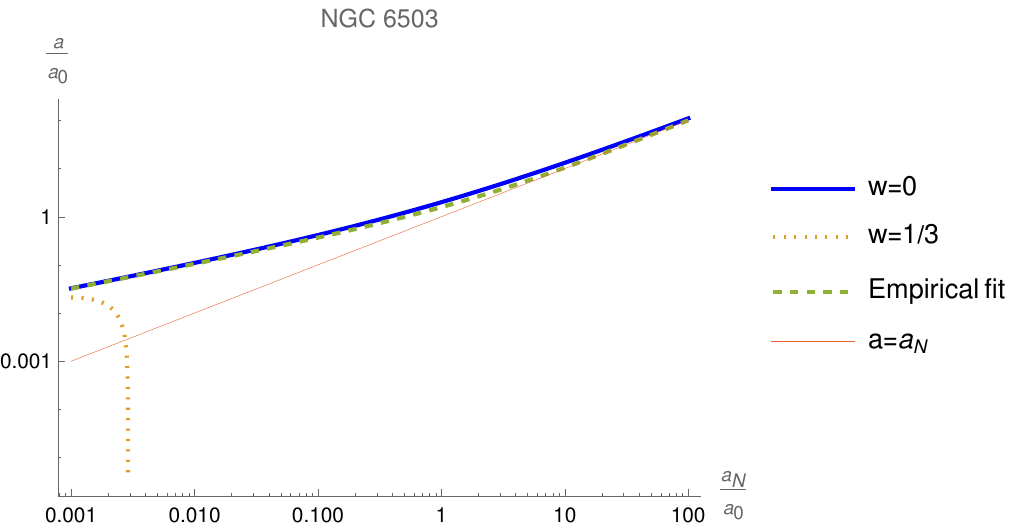}
\caption{RAR obtained for a disc dominated spiral NGC 6503, the parameter values being $a_0=1.5\times 10^{-10}~ ms^{-2},~\alpha=0.15\times 10^{-6}$}
%
\includegraphics[scale=.67]{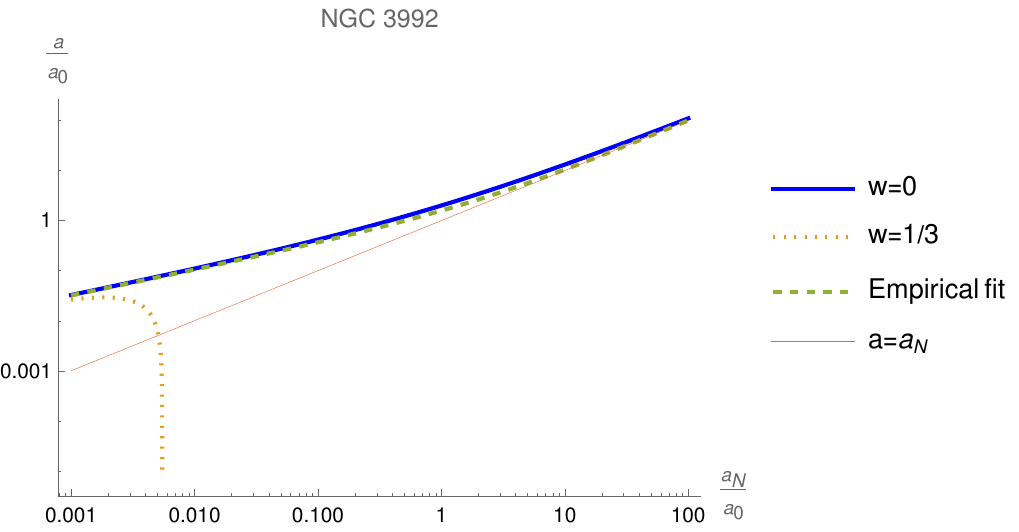}
\caption{RAR obtained for a bulge dominated spiral NGC 3992, the parameter values being $a_0=1.9\times 10^{-10}~ ms^{-2},~\alpha=0.64\times 10^{-6}$}
\end{figure}

In Figures 1-3, we present a log-log plot of the RAR resulting from eqs.(\ref{a-dust}) and (\ref{a-rad}), corresponding  cases $w=0$ and $w=\frac{1}{3}$ respectively. The three figures are representative of the three different types of SPARC galaxies \cite{mcgaugh} corresponding to bulge, disc and gas dominated spirals, respectively. 
A large value of the spatially averaged EOS is clearly disfavoured, whereas the RAR derived for small $w$ is consistent with data throughout the observed range of accelerations. 

\section{The Einstein Cluster solution}

An important model in the context of `dark matter' physics is the Einstein cluster \cite{einstein}, characterized by the property: $P_r=0$ . In Ref.\cite{sengupta26}, an approximate solution to the Einstein cluster was provided in the sense that its radial pressure vanishes in the large distance limit. Here we present an exact solution of the field equations (\ref{EE}) for the Einstein cluster, followed by an analysis of the resulting acceleration relations.

Let us recall the Einstein equations for the spherically symmetric metric (\ref{sph-sym}) \cite{sengupta26}:
\begin{eqnarray}\label{EFE}
&& \frac{1}{g}\Big[\frac{g'}{rg}+\frac{g-1}{r^2}\Big]=\rho,\nonumber\\
&& \frac{f'}{rfg}-\frac{1}{r^2}\Big(1-\frac{1}{g}\Big)=P_r,\nonumber\\
&& \frac{1}{2g}\Bigg[\frac{f''}{f}-\frac{f'}{2f}\Big(\frac{f'}{f}+\frac{g'}{g}\Big)+\frac{1}{r}\Big(\frac{f'}{f}-\frac{g'}{g}\Big)\Bigg]=P_\theta=P_\phi
\end{eqnarray}
As $P_r$ is trivial in this case, the three equations of motion above along with the condition (\ref{fg-cond}) forms a closed system to solve for the variables $f(r),~g(r),~\rho(r),~P_\theta(r)$. 
The equation involving the radial pressure then leads to:
\begin{eqnarray}
rf'(r)+f-\Big(\frac{r}{R}\Big)^{2\alpha}~=~0
\end{eqnarray}
The solution is given by:
\begin{eqnarray}\label{EC}
f~=~\frac{1}{1+2\alpha}\Big(\frac{r}{R}\Big)^{2\alpha}-\frac{\hat{C}R}{r}~=~\Big(\frac{r}{R}\Big)^{2\alpha} g^{-1}(r)
\end{eqnarray}
where $\hat{C}$ is a (dimensionless) integration constant. Using the Newtonian limit of the metric (\ref{EC}), this could be identified with the baryonic mass at the interior as:
\begin{eqnarray}
\hat{C}~=~\frac{2GM_B}{c^2R}
\end{eqnarray}

The solutions for the density and transverse pressure read:
\begin{eqnarray}\label{p-r}
8\pi G\rho &~=~&\frac{2\alpha}{r^2}\Big[\frac{1}{1+2\alpha}-\hat{C}\left(\frac{r}{R}\right)^{-1-2\alpha}\Big]
,\nonumber\\
8\pi G P_\theta &~=~&\frac{1}{r^2}\Big[\frac{\alpha^2}{1+2\alpha}- (1-\alpha)\hat{C}\left(\frac{r}{R}\right)^{-1 -2\alpha}\Big]~=~8\pi G P_\phi
\end{eqnarray}
As $r\rightarrow \infty$, the transverse and spatially averaged equations of state respectively become: $\frac{P_\theta}{\rho}\rightarrow \frac{\alpha}{2},~w\rightarrow \frac{\alpha}{3}$, which are manifestly small.

Based on the above solution, the circular velocity is obtained to be:
\begin{eqnarray}
\frac{v^2}{c^2}~=~\frac{rf'(r)}{2f(r)}~=~\frac{\alpha+\frac{\hat{C}}{2}(1+2\alpha)\left(\frac{r}{R}\right)^{-1-2\alpha}}{1-\hat{C}(1+2\alpha)\left(\frac{r}{R}\right)^{-1-2\alpha}}
\end{eqnarray}
As $r\rightarrow \infty$, $\frac{v^2}{c^2}\rightarrow \alpha$, reflecting a flat rotation curve in an asymptotic sense upto a moderate decline. Having found the desired solutions for the Einstein cluster, we now proceed to study the resulting RAR.

\begin{figure}
\includegraphics[scale=.67]{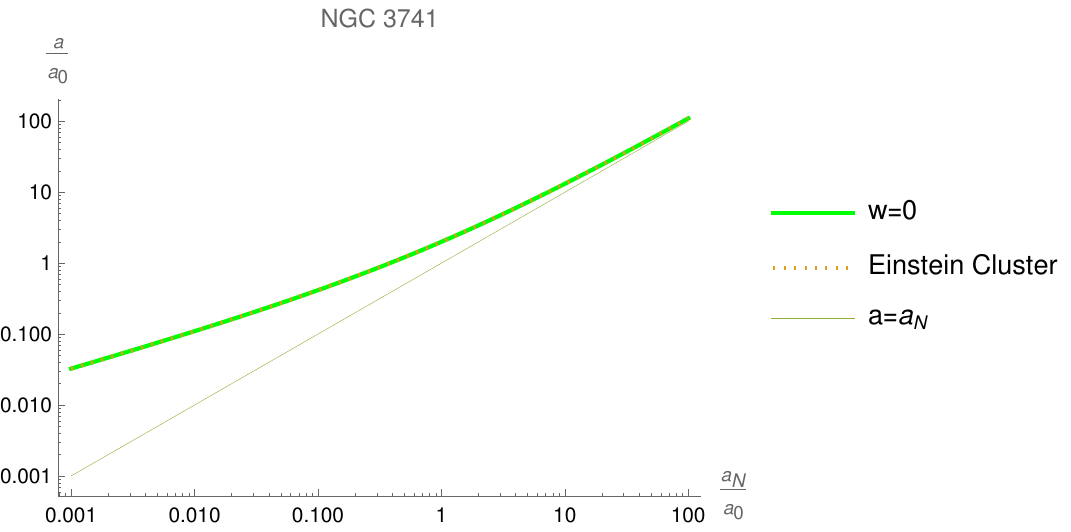}
\caption{RAR obtained for a dwarf spiral based on Einstein cluster}
%
\includegraphics[scale=.67]{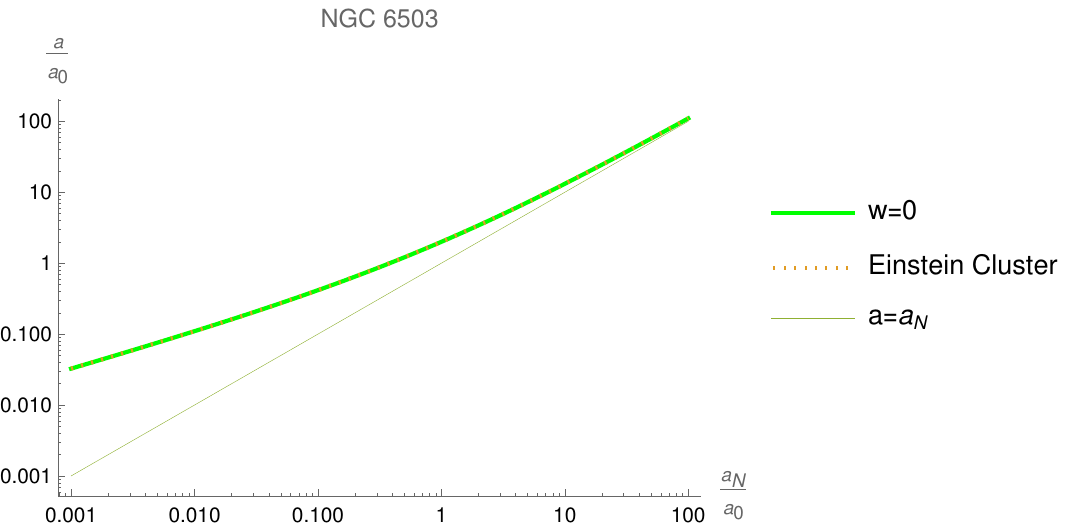}
\caption{RAR obtained for a disc dominated spiral based on Einstein cluster}
%
\includegraphics[scale=.67]{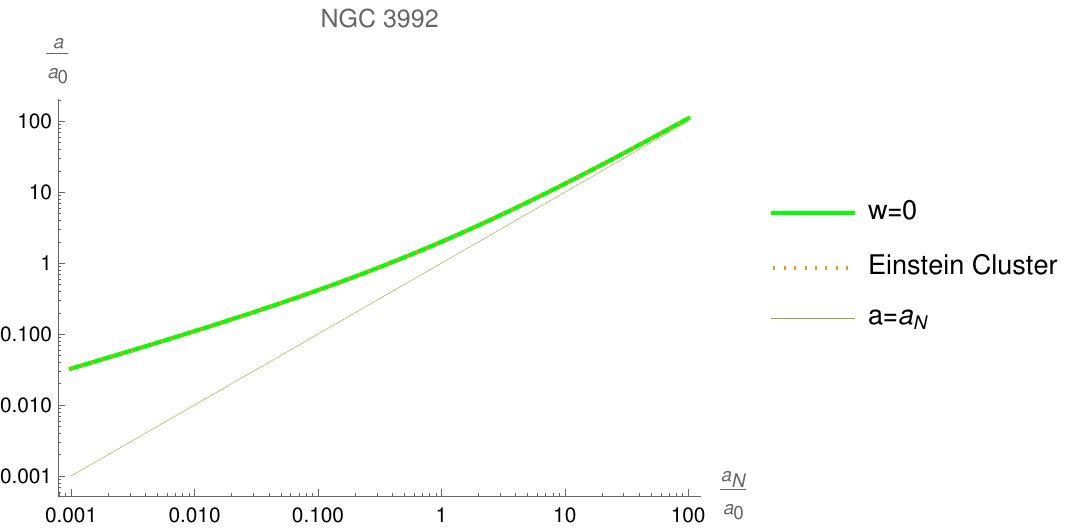}
\caption{RAR obtained for a bulge dominated spiral based on Einstein cluster }
\end{figure}
\subsection*{Radial acceleration relation:}

Employing the weak field approximation ($\hat{C}<<1$), we obtain the following expression for the dynamical acceleration:
\begin{eqnarray*}\label{a-ec}
a&~=~&\Big[\frac{\alpha c^2}{r}+\frac{(1+2\alpha)GM_B}{R^2}\left(\frac{r}{R}\right)^{-2-2\alpha}\Big]\Big[1+\frac{2GM_B}{c^2 R}\left(\frac{r}{R}\right)^{-1-2\alpha}\Big]\nonumber\\
&~\approx~&\frac{\alpha c^2}{r}+\frac{(1+4\alpha)GM_B}{r^2}\left(\frac{r}{R}\right)^{-2\alpha}
\end{eqnarray*}
Where we have ignored the higher order corrections as earlier since these are of no practical significance.
Using the definition of the emergent acceleration scale $a_0$, we may rewrite the above as:
\begin{eqnarray}
a~\approx~\sqrt{a_0 a_N}+a_N+\alpha a_N \Big[4+\ln\Big(\frac{R^2 a_N}{GM_B}\Big)\Big]
\end{eqnarray}

Fig.4-6 contain plots of the RAR above for the three different types of SPARC galaxies also considered earlier. The plot shows that the RAR for Einstein cluster (dotted lines) fits the data well, and is practically indistinguishable from the RAR profile for $w=0$ (solid lines). This is because the logarithmic correction terms in these two cases, even though being different, are indistinguishable given the current observational limits. However, with an improved accuracy, future observations could resolve this degeneracy.

\section{Conclusions}

Here we provide a dynamical explanation to the radial acceleration relations for spiral galaxies based on Einstein equations in presence of anisotropic pressure whose components are small (typically, $|P_{r,\theta}|\sim\alpha$). 
 Two candidate examples elucidated here are the non-ideal `dust' and Einstein cluster ($w=\frac{\alpha}{3}$). Both exhibit subleading logarithmic corrections with different coefficients, respectively. 

 The acceleration relations derived here reflect at least three different emergent acceleration scales in general. None of these are necessarily assumed to be fundamental. As a consequence, the empirical scaling laws \cite{tully77,*mcgaugh2000} are emergent.  This is in contrast with MOND, one of the most well-studied modified gravity approaches, which is built upon the assumption of a universal acceleration scale in nature. Inspite of this fundamental difference, the low and high acceleration limits for a small $w$ in our case is shown to resemble the same extremal limits as in the MOND phenomenology. To emphasize, however, the RAR is determined completely dynamically here, whereas for MOND its functional form needs to be chosen purely empirically.

We show that the RAR profiles obtained here for  the representative SPARC galaxies corresponding to all three types- dwarf, disc and bulge dominated spirals explain the observations well. The fact that a large $w$ ($w\lesssim 1$) is observationally disfavoured could be used to rule out certain geometric models proposed to address the `dark matter' problem. For instance, the nonlocal effects due to the embedding of the brane in the bulk in Braneworld models lead to an effective EOS of radiation ($w=\frac{1}{3}$) \cite{shiromizu}, which is shown to be inconsistent with the empirical RAR. These models could fit the data only if certain integration constants (`tidal charge') are chosen to be trivial, which is not a desirable feature. It could be an worthwhile exercise to find out  whether any of the extensions \cite{koushik} of  Einstein's theory could accomodate the RAR obtained here, potential candidates being the higher gauge-group motivated quadratic gravity \cite{stelle}, the 4D Einstein-Gauss-Bonnet formulation or gravity with an extra dimension of zero proper length \cite{sengupta,sengupta1}.

\acknowledgments 
The support (in part) of the ARG-MATRICS grant  ANRF/ARGM/2025/000231/TS funded by the ANRF, Govt. of India is gratefully acknowledged.

\bibliography{FRC-RAR}

 \end{document}